\documentclass[10pt,conference]{IEEEtran}

\usepackage{cite}
\usepackage{amsmath,amssymb,amsfonts}
\usepackage{graphicx}
\graphicspath{{figures/}}
\usepackage{xcolor}
\usepackage{enumitem}
\usepackage{tikz}
\usepackage{algorithm}
\usepackage{algpseudocode}
\title{A Dual-loop Agentic Framework for Automated Generation of Industrial FBD Programs}

\author{
\IEEEauthorblockN{Qiang Liu, Dongxia Wang}
\textit{Zhejiang University}\\
Hangzhou, China  \\
\{qiang.liu, dxwang\}@zju.edu.cn
\and
\IEEEauthorblockN{Wenhai Wang}
\IEEEauthorblockA{\textit{Hangzhou Uwntek Automation System Co.,Ltd.} \\
Hangzhou, China \\
wangwenhai@uwntek.com}
}

\begin{document}
\maketitle


\begin{abstract}
Large language models (LLMs) are increasingly applied to programmable logic controller (PLC) programming, yet existing work focuses almost exclusively on textual Structured Text (ST). In industrial practice, and in process automation in particular, much control logic is engineered in Function Block Diagram (FBD), where proven control strategies are kept as reusable templates. Generating FBD is substantially harder than generating ST. An FBD is a typed dataflow graph whose correctness depends on global topological properties, and a single unresolved reference renders a diagram unimportable. As a result, LLMs rarely obtain the compiler and runtime feedback that has made closed-loop ST generation successful, and existing FBD approaches remain open-loop, leaving correction and testing to the engineer. We present a dual-loop agentic framework that generates FBD programs without human intervention. In the inner loop, an agent retrieves block definitions on demand and incrementally constructs a typed FBD graph under deterministic topological guardrails; the graph is then compiled into PLCopen XML and schema-validated, aiming for an importable candidate. In the outer loop, CODESYS imports and compiles the program and executes it on a soft PLC against requirement-linked test cases, and compiler diagnostics and functional counterexamples are returned to the agent for evidence-grounded repair. We evaluated the framework on 294 FBD task specifications, with one repetition per task. We also compared targeted variants that disable knowledge retrieval, incremental construction, structural interception, or industrial-feedback repair. The framework passed the end-to-end functional evaluation on 290 tasks (98.64\%). Its mean per-task resource use was 50,240 tokens and 111.65 seconds of time.

\end{abstract}


\section{Introduction}
\label{sec:introduction}

Programmable logic controllers (PLCs), often programmed in IEC~61131-3 standard languages~\cite{iec61131-3,tiegelkamp2010iec},
are the core of industrial automation, executing the control logic of manufacturing and process plants. 
Control engineering is labor-intensive, constituting one of the major cost of automation projects~\cite{gutermuth2014novel}.
Large language models (LLMs), owing to their strong capabilities in natural-language understanding and reasoning, have substantially transformed software development~\cite{chen2021codex,hou2024llm4se,yang2024sweagent} and are increasingly being applied to PLC programming, which focused almost exclusively on generating textual Structured Text (ST) code, ranging from prompting studies~\cite{koziolek2023chatgpt} to agentic/multi-agent frameworks such as LLM4PLC~\cite{fakih2024llm4plc}, Agents4PLC~\cite{liu2026agents4plc}, and AutoPLC~\cite{yang2025autoplc}.

However, this focus on textual language such as ST leaves a considerable gap to industrial practice, in which a substantial portion of control logic is developed in the graphical languages of IEC~61131-3, such as Ladder Diagram and Function Block Diagram (FBD)~\cite{zhang2024exploring,glick2025llm4sfc}. In particular, FBD prevails in process automation, where 
proven strategies (cascade, ratio, feed-forward, split-range) are kept as FBD templates and reused across projects rather than implementing algorithms from scratch~\cite{koziolek2026spec2control}. 

Leveraging LLMs for graphical FBD generation is far more challenging than textual ST generation, 
as an FBD program is a typed dataflow graph whose correctness depends on complex global topological properties, such as pin connectivity, type compatibility, and admissible feedback paths.
A single unresolved reference may render a generated diagram invalid (not importable to an IDE). Indeed, a recent comparative study reports that LLMs capable of producing functional ST remain considerably more error-prone on FBD~\cite{froming2026generation}. As a consequence, compared to common and successful textual language generation loop~\cite{fakih2024llm4plc,liu2026agents4plc}, LLMs can hardly obtain meaningful feedback which requires the FBD diagram be imported and compiled by the vendor's IDE.


Due to these challenges, research on LLM-based FBD generation remains scarce. Prior studies have explored prompting LLMs with ASCII-art representations of graphical programs~\cite{zhang2024exploring} and benchmarking LLM-generated PLCopen XML in CODESYS~\cite{froming2026generation}. However, neither has constructed a closed loop using compilation or test feedback to further improve the generated FBDs. The most comprehensive approach to date, Spec2Control~\cite{koziolek2026spec2control}, derives FBDs from control narratives through a linear chain of prompts, deterministically converts the resulting pseudo-code into an IDE-importable format such as PLCopen XML, and loads the diagram into the PLC IDE, where correction and testing are left to the engineer. This workflow remains an open loop in the following respects: well-formedness is checked by an additional LLM rather than enforced during construction; the diagram is neither compiled nor functionally tested within the workflow, which the authors acknowledge as a threat to validity; and no compilation or test feedback is returned to the model for continuously improving the generation quality. \emph{The PLC IDE thus serves merely as the \emph{destination} of the generation rather than as an active \emph{participant} in its synthesis, and the generated FBDs cannot be improved based on feedback from the IDEs.}

To address this gap, we propose a \emph{dual-loop agentic framework} to automatically generate correct FBD programs,
with no human intervention
(Fig.~\ref{fig:framework}). 
Our key insight is two-fold. First, a generated program can receive meaningful feedback from the PLC programming platform only once it is a valid FBD that the IDE accepts; we therefore ensure validity through \emph{multi-stage checks} before the program ever reaches the IDE. Second, once a candidate is importable, the platform's compiler and soft PLC become a source of \emph{concrete evidence}, revealing errors that only compilation and execution can expose, which we feed back to the agent to drive \emph{automatic, evidence-grounded repair}. These two insights correspond to the two loops of our framework. In the \emph{inner loop}, given a natural-language requirement and a typed interface contract, the agent retrieves block definitions from a function-block library through tool calls and incrementally constructs a typed FBD graph on a persistent canvas. Deterministic topological guardrails, such as pin-occupancy checking and cycle prevention, reject invalid operations with local diagnostics, intercepting structural errors before they enter the candidate. The completed graph is then deterministically compiled into PLCopen XML and validated against the PLCopen schema, so that the resulting XML represents a valid, importable FBD. In the \emph{outer loop}, CODESYS imports and compiles the XML and executes it on a soft PLC against requirement-linked test cases in a software-in-the-loop (SIL) setting. Compiler diagnostics and functional counterexamples are returned to the agent to ground its repair. Unlike existing open-loop approaches, our framework thus turns the PLC programming platform from a mere recipient of the generated program into an active driver of its improvement.

We evaluate our framework on a benchmark of FBD programming tasks and address three research questions. \textbf{RQ1 (Effectiveness):} What end-to-end functional pass rate does our framework achieve, and how does its PLCopen XML schema validity compare with that of the state-of-the-art open-loop FBD generation architecture~\cite{koziolek2026spec2control}? \textbf{RQ2 (Efficiency):} What model-call, token, and wall-time costs are associated with each approach, and how do these costs relate to the observed outcomes? \textbf{RQ3 (Ablation):} How do the individual mechanisms: on-demand knowledge access, incremental construction, generation-time structural guardrails, and compiler and functional-test feedback with repair, contribute to the framework's performance?

On 294 tasks, our complete method achieves a 98.64\% end-to-end functional pass rate (290/294). 
Among the ablations, disabling generation-time structural guardrails causes the largest observed decrease in pass rate, from 98.64\% to 94.22\%. Disabling repair yields 96.94\%, while removing retrieval or incremental construction yields 98.98\% in each case.

In summary, we make the following main contributions:
\begin{itemize}
\item To the best of our knowledge, we present the first agentic FBD generation framework that incorporates the PLC compiler and functional testing feedback into the synthesis loop, thereby advancing LLM-based PLC programming beyond textual ST and open-loop generation toward more practical industrial engineering practice.
\item We enforce multi-stage checks to ensure structural validity of FBD generation. These design principles may shed light to other block-based notations such as Ladder Diagram, SFC, and IEC~61499.
\item On comprehensive FBD generation tasks, we compare our framework with the state-of-the-art open-loop generation architecture and conduct an ablation study, showing its superior effectiveness and efficiency.
\end{itemize}

\section{Background}
\label{sec:background}

\subsection{PLC Programming Platform and PLC Execution}
\label{sec:bg-platform}
A PLC (programmable logic controllers) programming platform is an integrated software environment used to program, compile, and execute control logic for PLCs. We choose CODESYS in this paper, an IEC~61131-3 programming platform, for its manufacturer independence and free development environment.
Its development system imports PLCopen XML~\cite{codesysPLCopenImport} and compiles the project into an application, and CODESYS Control Win, a soft PLC that turns a Windows PC into an IEC~61131-3 controller, executes it~\cite{codesysControlWin}. While the application runs, clients access its variables through OPC~UA (IEC~62541)~\cite{iec62541}; the CODESYS OPC~UA server publishes the configured variables for browsing, reading, and writing~\cite{codesysOPCUA}. Executing and testing control software against simulated inputs in this way, before deployment, is known as software-in-the-loop (SIL) testing and is established practice in virtual commissioning~\cite{lechler2019virtual}.

A PLC executes the program cyclically: in each scan, it reads its inputs, evaluates the network once, and writes its outputs, so timing and latching behavior arises from state retained across scans~\cite{tiegelkamp2010iec}.

\subsection{Function Block Diagrams}
\label{sec:bg-fbd}
\begin{figure}[h]
\centering
\begin{tikzpicture}[font=\scriptsize,>=stealth,
  blk/.style={draw, thick, minimum width=11mm, minimum height=10mm},
  var/.style={draw, rounded corners=2pt, inner sep=2pt, minimum height=3.6mm}]
\node[blk] (sr) at (0,0) {};
\node[above] at (sr.north) {\texttt{SR} \texttt{Latch}};
\node[anchor=west] at ([yshift=2.5mm]sr.west) {S1};
\node[anchor=west] at ([yshift=-2.5mm]sr.west) {R};
\node[anchor=east] at ([yshift=2.5mm]sr.east) {Q1};
\node[blk] (ton) at (2.6,0) {};
\node[above] at (ton.north) {\texttt{TON} \texttt{Delay}};
\node[anchor=west] at ([yshift=2.5mm]ton.west) {IN};
\node[anchor=west] at ([yshift=-2.5mm]ton.west) {PT};
\node[anchor=east] at ([yshift=2.5mm]ton.east) {Q};
\node[var, anchor=east] (start) at (-1.25,0.25) {\texttt{Start}};
\node[var, anchor=east] (stop) at (-1.25,-0.25) {\texttt{Stop}};
\node[var, anchor=east] (pt) at (1.4,-0.25) {\texttt{T\#5s}};
\node[var, anchor=west] (pump) at (3.9,0.25) {\texttt{Pump}};
\draw[->] (start.east) -- ([yshift=2.5mm]sr.west);
\draw[->] (stop.east) -- ([yshift=-2.5mm]sr.west);
\draw[->] ([yshift=2.5mm]sr.east) -- ([yshift=2.5mm]ton.west);
\draw[->] (pt.east) -- ([yshift=-2.5mm]ton.west);
\draw[->] ([yshift=2.5mm]ton.east) -- (pump.west);
\end{tikzpicture}
\caption{An FBD that switches \texttt{Pump} on 5\,s after \texttt{Start} and off on \texttt{Stop}, using instances of the stateful blocks \texttt{SR} and \texttt{TON}.}
\label{fig:fbd-example}
\end{figure}
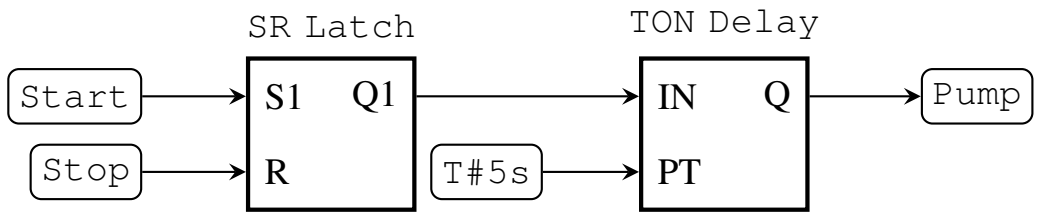

IEC~61131-3 standardizes the PLC programming languages: textual Instruction List and Structured Text, graphical Ladder Diagram and Function Block Diagram (FBD), and Sequential Function Charts for structuring sequences~\cite{iec61131-3,tiegelkamp2010iec}. An FBD program is a network of variables, constants, \emph{functions}, and \emph{function blocks}, whose typed pins are connected by signal lines (Fig.~\ref{fig:fbd-example}). Functions such as \texttt{AND} or comparisons are stateless, whereas each instance of a function block, such as the standard timers (\texttt{TON}), counters (\texttt{CTU}), and bistables (\texttt{SR}), keeps internal memory~\cite{tiegelkamp2010iec}. 

The meaning of an FBD thus lies in its topology, which must satisfy structural constraints: connected pins need compatible types and directions, an input has at most one driver, required inputs must be connected, and, because a network is evaluated in data-flow order within a scan, a dependency cycle is well defined only if it passes through retained state. Our topological guardrails check exactly these constraints (Section~\ref{sec:guardrails}).

\subsection{PLCopen XML}
\label{sec:bg-xml}
PLC programs are exchanged between engineering tools as PLCopen XML, defined by PLCopen TC6~\cite{plcopen2009tc6} and standardized as IEC~61131-10~\cite{iec61131-10}. For FBD, it encodes the diagram itself: every element has a numeric \texttt{localId}, a connection is stored at its destination pin as a \texttt{refLocalId} to the source element plus the source pin's \texttt{formalParameter}, and every element carries a graphical \texttt{position}~\cite{plcopen2009tc6}. The meaning of a diagram is therefore spread over identifier references that must agree across a verbose document, and one dangling reference makes it unimportable~\cite{froming2026generation}. This is why our agent operates on DesignIR and leaves identifiers and positions to a deterministic converter (Sections~\ref{sec:designir} and~\ref{sec:lowering}).

\subsection{Functional Testing}
\label{sec:testing}
For functional testing, an executable oracle specifies input conditions and the expected output values at defined observation points. A test sequence applies the inputs to the running application and compares the observed outputs with these expectations. Because control logic carries state across scans, a sequence can consist of multiple steps, so that it checks both the response to an input and the state carried into later steps. In our framework, the platform and such test sequences form the outer loop (Section~\ref{sec:outer}).
\section{Dual-Loop Agentic Framework}
\label{sec:framework}
\label{sec:method}

\begin{figure*}[t]
\centering
\includegraphics[width=\textwidth]{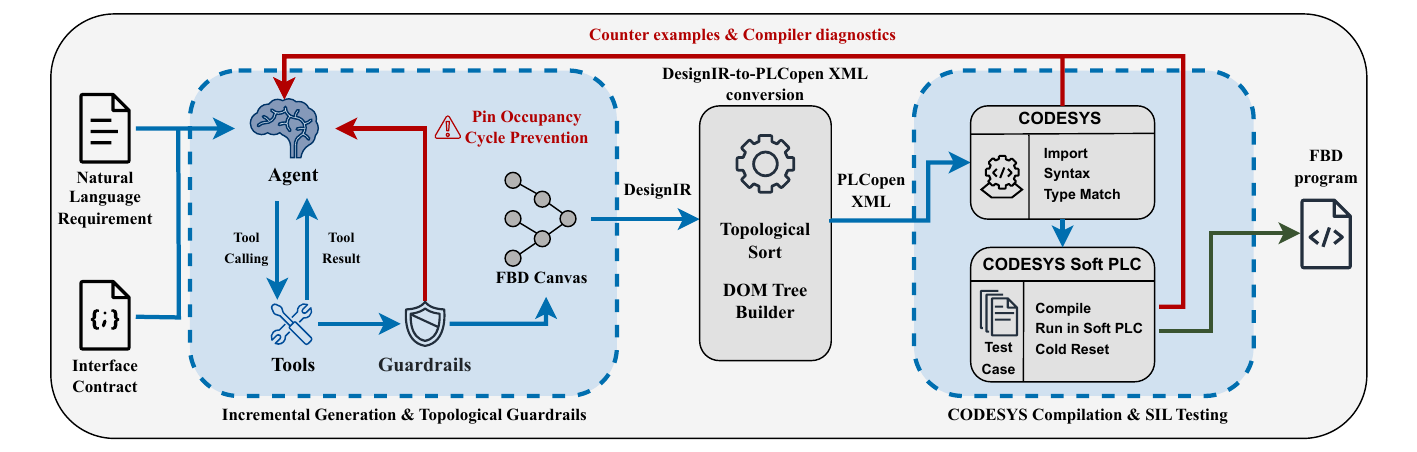}
\caption{Overview of the dual-loop agentic framework. In the inner loop, the agent queries the function-block library and incrementally constructs an FBD graph through tool calls, while topological guardrails reject structurally invalid edits. The completed graph is deterministically converted into PLCopen XML. In the outer loop, CODESYS compiles the program and executes it on a soft PLC against requirement-linked tests; compiler diagnostics and failing test steps are returned to the agent for repair.}
\label{fig:framework}
\end{figure*}

Fig.~\ref{fig:framework} gives an overview of our framework. We first define the FBD generation task and the levels of correctness that a generated program must satisfy (Section~\ref{sec:problem}), and introduce DesignIR, the typed graph representation on which the agent operates (Section~\ref{sec:designir}). We then describe the inner loop, in which the agent incrementally constructs a candidate through tool calls (Section~\ref{sec:inner}) under topological guardrails (Section~\ref{sec:guardrails}); the deterministic generation of PLCopen XML (Section~\ref{sec:lowering}); and the outer loop, in which CODESYS compilation and soft-PLC testing provide the evidence for repair (Section~\ref{sec:outer}).

\subsection{Problem Overview}
\label{sec:problem}

An FBD generation task consists of a natural-language requirement $S$, a typed interface contract $P$, and a task test oracle $O$. The interface contract declares the names, directions, and IEC data types of the program's input and output variables, and the oracle consists of requirement-linked test cases whose steps specify inputs and expected outputs. The agent receives $S$ and $P$ and can query a frozen function-block library $\mathcal{L}$, which defines, for each supported operator and function block, its pins, pin directions and types, whether it requires an instance name, and whether it is stateful. The test oracle $O$ is retained by the evaluator and is never exposed to the agent.

A generated program must satisfy three successively stronger levels of correctness:
\begin{enumerate}[leftmargin=*,nosep]
\item \textbf{Structural validity:} the program graph is well formed with respect to $\mathcal{L}$ and $P$ (Section~\ref{sec:guardrails}).
\item \textbf{Compilability:} its PLCopen XML can be imported and compiled by CODESYS without reporting errors.
\item \textbf{Functional conformance:} executed on the soft PLC, it produces the expected outputs in every test step of $O$.
\end{enumerate}
Structural validity can be decided on the graph alone, whereas compilability and functional conformance can be decided only by the IDE platform (CODESYS). Moreover, the platform can return meaningful feedback only for a program that it accepts. The framework therefore separates the two concerns, which correspond to the two key insights of our approach. First, it ensures structural validity through \emph{multi-stage checks} before a candidate ever reaches CODESYS: (i) every edit is checked by the topological guardrails before it is applied, (ii) completeness is checked when construction ends, (iii) the completed graph is checked again against all rules before XML generation (Section~\ref{sec:guardrails}), and (iv) the generated XML is validated against the PLCopen schema (Section~\ref{sec:lowering}). Second, only candidates that pass all these stages are imported, compiled, and executed, and the compiler diagnostics and failing test steps obtained from the platform serve as the \emph{concrete evidence} that drives repair in the outer loop (Section~\ref{sec:outer}). Next, we present these key components one by one.

\subsection{DesignIR: A Typed Graph Representation of FBD}
\label{sec:designir}

\textbf{Motivation.} The representation in which the agent expresses a candidate determines which errors it can make and when they can be caught. Generating PLCopen XML directly forces the model to produce identifiers, cross-references, and positions that carry no design intent, and a single inconsistency makes the diagram unimportable (Section~\ref{sec:bg-xml}); accordingly, LLMs are far more error-prone on FBD than on ST~\cite{froming2026generation}. Prior work has therefore turned to lighter representations: ASCII-art renderings of graphical programs~\cite{zhang2024exploring}, a reduced textual representation of SFCs generated under constrained decoding~\cite{glick2025llm4sfc}, and, closest to ours, the pseudo-code notation of Spec2Control, which limits the model's output to block instantiations, connections, and parameters~\cite{koziolek2026spec2control}. These representations shorten the output, but they remain text that is produced in one pass and checked only afterwards, by a parser or, in Spec2Control, by a further LLM call. Constrained decoding can enforce the syntax of such text, but not typed, graph-level properties such as pin compatibility, single drivers, or admissible cycles.

\textbf{Design principles.} DesignIR instead serves as the typed state of the construction process, which the agent edits and the guardrails check. It follows three principles:
\begin{enumerate}[leftmargin=*,nosep]
\item \emph{Only design decisions.} The agent specifies what a control engineer decides, namely which blocks to instantiate, how to wire them, and which constants to supply; everything derivable, such as XML identifiers, instance details, and positions, is generated deterministically (Section~\ref{sec:lowering}).
\item \emph{Typed and resolvable.} Every endpoint refers to a block pin or an interface variable whose direction and type are known from $\mathcal{L}$ or $P$, so a connection can be checked locally the moment it is proposed.
\item \emph{Graph-native.} Nodes and wiring are separate records, and a connection is a first-class object rather than a back-reference stored inside its destination, as in PLCopen XML. Adding or removing a block or a connection is therefore a single self-contained edit, which enables incremental construction under the guardrails (Sections~\ref{sec:inner} and~\ref{sec:guardrails}).
\end{enumerate}

\textbf{Structure.} DesignIR is a JSON-serializable, program-level record composed of program metadata and three collections: variable declarations, block declarations, and directed connections (Table~\ref{tab:designir-schema}). A candidate is thus a graph $G=(V,E)$ whose vertices denote declared variables, supported operators, or instantiated function blocks, and whose edges connect typed values to typed pins. A connection names a source endpoint and a destination endpoint, and a block endpoint identifies both a block ID and a pin. The block ID is a local numeric-string reference, and the block type is resolved against $\mathcal{L}$.


\begin{table*}[t]
\centering
\small
\caption{Core records in the DesignIR schema.}
\label{tab:designir-schema}
\setlength{\tabcolsep}{4pt}
\begin{tabular}{p{0.13\textwidth}p{0.33\textwidth}p{0.48\textwidth}}
\hline
Record & Fields & Meaning \\
\hline
Program & \texttt{project\_name}, \texttt{pou\_name}, \texttt{pou\_type} & Program identity; the current schema supports the \texttt{program} POU type. \\
Variable & \texttt{name}, \texttt{data\_type}, \texttt{direction}; \texttt{initial\_value}, \texttt{comment} & A task input, task output, or internal variable with an IEC data type. \\
Block & \texttt{id}, \texttt{type}; \texttt{instance\_name} & A library operator or function-block instance; the library's instancing rule determines whether an instance name is required, and non-instantiable operators have none. \\
Endpoint & \texttt{node\_kind} & Variable: \texttt{node\_id}; block pin: \texttt{node\_id} and \texttt{pin\_name}; constant: \texttt{literal}. \\
Connection & \texttt{source}, \texttt{destination} & One directed value flow. A constant can be a source; a variable or block pin is the destination. \\
\hline
\end{tabular}
\end{table*}

\textbf{Example.} The program $Y=A\land B$ declares Boolean inputs $A$ and $B$, a Boolean output $Y$, and an \texttt{AND} block with local ID \texttt{"1"}. Its \texttt{connections} array contains an edge from variable endpoint $A$ to block endpoint $(\texttt{"1"},\texttt{In1})$, an edge from $B$ to $(\texttt{"1"},\texttt{In2})$, and an edge from $(\texttt{"1"},\texttt{Out1})$ to variable endpoint $Y$. Because $\mathcal{L}$ supplies the direction and type of every pin, each edge can be resolved and checked before any XML is generated.

\subsection{Inner Loop: Tool-based Incremental Construction}
\label{sec:inner}

The inner loop produces a candidate FBD that is structurally valid by construction. Existing approaches ask the LLM to emit a complete program in one pass, either directly as PLCopen XML~\cite{froming2026generation} or as pseudo-code that is converted afterwards~\cite{koziolek2026spec2control}, and check well-formedness by a further LLM call, only after the whole program has been written. The model must therefore get every block, pin, and cross-reference right at once, and an error is discovered far from the decision that caused it. We instead let the agent \emph{build} the diagram step by step through available tools, following three design principles.

\textbf{(1) The LLM makes design decisions and the canvas does the bookkeeping.} The agent never writes XML or chooses identifiers. It decides which blocks to use and how to wire them, while a persistent graph (the \emph{canvas}) assigns block IDs, maintains references, and later emits PLCopen XML deterministically (Section~\ref{sec:framework}). The identifier-based cross-references that make PLCopen XML fragile are thus outside the model's responsibility.

\textbf{(2) Block knowledge is acquired on demand.} Instead of placing the full library $\mathcal{L}$ in the prompt, which scales poorly with library size, the agent searches $\mathcal{L}$ and retrieves the specification of a block when it needs it, during construction as well as during repair. A specification exposes not only pins, directions, and types, but also the instancing and state attributes that are otherwise implicit in vendor documentation.

\textbf{(3) Every edit is small and checked where it is made.} Because the graph grows one operation at a time, each operation can be validated in isolation, and a violation is reported at the edit that introduces it, together with a local diagnostic, rather than after a complete program exists. The agent can then correct the error immediately, while the relevant context is still at hand. The guardrails applied to check each edit are described in Section~\ref{sec:guardrails}.

\textbf{Tools.} The agent interacts with the library and the candidate exclusively through the available tools in Table~\ref{tab:construction-tools}. \emph{Query tools} search $\mathcal{L}$ by block name and description and return a block's full specification. \emph{Edit tools} operate on the canvas: they declare variables, add blocks, connect endpoints, and remove existing declarations, blocks, or connections. When a block is added, the canvas assigns its ID and returns it to the agent for use in later connections, and the agent can inspect the current graph and its revision at any time. Construction ends when the agent calls \texttt{finalize\_design}, which triggers a final completeness check; if the agent stops without calling it, the controller triggers the same check.

For comparison, the controller also offers a one-shot interface, \texttt{submit\_design}, which accepts a complete DesignIR in a single call and applies the same validation rules. It isolates the effect of incremental construction from that of the validation rules themselves and serves as a comparison condition in our experiments (Section~\ref{sec:experiments}).

\begin{table}[t]
\centering
\footnotesize
\caption{Agent tools for block knowledge and DesignIR construction.}
\label{tab:construction-tools}
\setlength{\tabcolsep}{3pt}
\renewcommand{\arraystretch}{1.05}
\begin{tabular}{@{}p{0.46\columnwidth}p{0.52\columnwidth}@{}}
\hline
Tool (arguments) & Operation \\
\hline
\multicolumn{2}{@{}l}{\emph{Query tools (on-demand knowledge)}} \\
\texttt{search\_blocks}(\texttt{query}) & Search block names and descriptions. \\
\texttt{get\_block\_spec}(\texttt{block\_type}) & Return pins, directions, types, and instancing and state attributes. \\
\hline
\multicolumn{2}{@{}l}{\emph{Edit tools (incremental construction)}} \\
\texttt{add\_variables}(records) & Declare interface and internal variables (\texttt{name}, \texttt{data\_type}, \texttt{direction}). \\
\texttt{add\_blocks}(records) & Add library blocks (\texttt{type}, optional \texttt{instance\_name}); the canvas assigns block IDs. \\
\texttt{add\_connections}(records) & Connect \texttt{source} to \texttt{destination} endpoints. \\
\texttt{remove\_\{variable,block,} \texttt{connection\}} & Remove a declaration, block, or connection by name, ID, or endpoints. \\
\texttt{read\_design}() & Return the current graph and its revision. \\
\texttt{finalize\_design}() & Request final completeness validation. \\
\hline
\multicolumn{2}{@{}l}{\emph{One-shot interface (comparison condition)}} \\
\texttt{submit\_design}(DesignIR) & Submit a complete graph for the same structural validation. \\
\hline
\end{tabular}
\end{table}

\subsubsection*{Topological Guardrails}
\label{sec:guardrails}

The guardrails are deterministic structural rules that resolve every endpoint against the interface contract $P$ or a block definition in $\mathcal{L}$:
\begin{itemize}[leftmargin=*,nosep]
\item \emph{Reference and direction:} pin names and directions match the library definitions; a connection originates at an output pin or a readable source variable and terminates at an input pin or a writable destination variable.
\item \emph{Type compatibility:} whether two types can be connected directly is determined by the framework's declared type rules; a disallowed cross-type connection requires a supported explicit conversion block.
\item \emph{Pin occupancy:} each destination has at most one driver.
\item \emph{Required inputs:} every required static input of a block is driven.
\item \emph{Interface conformance:} interface variables match the names, directions, and types declared in $P$.
\item \emph{Cycle prevention:} a directed cycle consisting only of same-scan combinational blocks is rejected, whereas a cycle that contains a block marked as stateful in $\mathcal{L}$ is accepted as state feedback.
\item \emph{Completeness:} all required variables, blocks, and connections are present.
\end{itemize}

As explained, these guardrails help intercept errors at the moment they are introduced. Each proposed edit is checked before it is applied. If it violates a rule, the edit is rejected, the canvas remains unchanged, and the agent receives a diagnostic that identifies the violated rule and the affected graph element; the agent can then submit a corrected edit. Completeness is checked when construction ends; if the graph is incomplete, the agent receives the corresponding diagnostics and continues construction. One class of deviation is corrected rather than rejected: when a non-instantiable operator is submitted with an instance name, the framework removes the name during normalization and records the correction. Finally, the completed graph is checked again against all rules before XML generation. Together with the schema validation described next, these checks form the multi-stage checks that keep structurally invalid candidates from reaching CODESYS.

\subsubsection*{Deterministic PLCopen XML Generation}
\label{sec:lowering}

Once a complete DesignIR passes validation, a deterministic converter, which involves no LLM, generates a structured PLCopen XML document from it using the interface contract and the block definitions in $\mathcal{L}$. It builds a dependency graph among block instances, groups mutually reachable blocks into strongly connected components, and topologically orders the resulting acyclic component graph. Components with the same ordering priority, and blocks within one component, are ordered deterministically by block ID. The converter assigns XML identifiers and emits block elements in a deterministic topological order with deterministic tie-breaking. This order controls only the XML serialization; it does not specify the PLC's runtime execution order, and the converter does not set an \texttt{executionOrderId}. The converter assigns fixed positions to the generated elements rather than computing an automatic visual layout. As the last of the multi-stage checks, the generated document is validated against the frozen PLCopen XML schema before it is passed to CODESYS; a candidate whose XML fails this validation is reported as a schema failure.


\subsection{Outer Loop: Evaluation and Feedback-Guided Repair}
\label{sec:outer}

The inner loop guarantees that a candidate is structurally valid, but not correctness yet. We next incorporate compilation and functional test through the vendor's IDE platform in the outer loop, whose resulting compiler diagnostics and test failures are serving as concrete evidence for repair.

\textbf{Compilation and soft-PLC testing.} The outer loop evaluates a candidate on the actual IDE platform through two adapters. The engineering adapter imports the XML into CODESYS and compiles the project. After a successful compilation, it downloads the project to the CODESYS Control Win~V3 soft PLC, creates the boot application, starts the application, and confirms that its state is RUN. The runtime adapter then connects to the soft PLC through OPC~UA, resolves the task's typed variables, and executes the oracle: for each test step, it writes the inputs and reads the outputs, which are compared with the expected values.

\textbf{Evidence-grounded repair.} The framework returns feedback to the agent only for failures attributable to the candidate program, of which there are two kinds:
\begin{itemize}[leftmargin=*,nosep]
\item a CODESYS import or compilation error classified as a program error, for which the feedback contains the structured compiler diagnostics; and
\item an output mismatch in an executed oracle step, for which the feedback contains the failing step, its inputs, and the expected and observed outputs.
\end{itemize}
Given eligible feedback, the agent revises the current candidate on the canvas with the same tools, so every repair edit again passes through the guardrails, and each revised candidate is converted and evaluated through the same path as the original. 

\textbf{Procedure and budget.} Alg.~\ref{alg:method-pseudocode} summarizes the complete procedure as two interacting parts: typed graph construction under the guardrails (the inner loop, procedure $\operatorname{Construct}$) and evaluation with bounded repair (the outer loop, lines~4--12). Here, $G$ is the persistent DesignIR graph, $a$ an agent action, $\delta$ a proposed graph edit, $d$ a guardrail diagnostic, $f$ the latest structural diagnostic or eligible evaluation feedback, $X$ the PLCopen XML, $y$ the evaluation result, and $\bot$ denotes that construction produced no complete candidate. Initial generation and repair share one budget account $\mathcal{B}$ with separate limits on model calls, tool calls, cumulative tokens, and wall-clock time; the repair-round limit $R_{\max}$ is imposed separately. The test oracle $O$ is used only by the evaluator.

\begin{algorithm}[!t]
\caption{Dual-loop FBD generation and evaluation}
\label{alg:method-pseudocode} 
\label{alg:method-pseudocode}
\small
\begin{algorithmic}[1]
\Require Requirement $S$, interface $P$, library $\mathcal{L}$, oracle $O$, limits $\mathbf{B}_{\max}$
\Ensure Candidate $(G,X)$ and result $y$; repair limit $R_{\max}=2$
\State $\mathcal{B}\gets\Call{InitializeBudget}{\mathbf{B}_{\max}}$; $f\gets\varnothing$
\State $G\gets\Call{Construct}{S,P,\mathcal{L},\varnothing,f,\mathcal{B}}$
\State \textbf{if} $G=\bot$ \textbf{ then return} generation failure
\For{$r\gets 0$ \textbf{to} $R_{\max}$}
    \State $X\gets\Call{ToPLCopenXML}{G}$
    \State \textbf{if} schema validation fails \textbf{ then return} schema failure
    \State $y\gets\Call{Evaluate}{X,O}$ \Comment{CODESYS, software PLC, and OPC UA}
    \State \textbf{if} $y=\mathrm{PASS}$ \textbf{ then return} $(G,X,y)$
    \State \textbf{if} $y$ is ineligible or $r=R_{\max}$ \textbf{ then return} $(G,X,y)$
    \State $f\gets\Call{Feedback}{y}$
    \State $G\gets\Call{Construct}{S,P,\mathcal{L},G,f,\mathcal{B}}$
    \State \textbf{if} $G=\bot$ \textbf{ then return} repair-generation failure
\EndFor
\Procedure{Construct}{$S,P,\mathcal{L},G,f,\mathcal{B}$}
    \While{$\Call{BudgetAvailable}{\mathcal{B}}$}
        \State $a\gets\Call{AgentAction}{S,P,G,f}$
        \State \textbf{if} $a=\Call{Query}{q}$: send $\Call{Search}{\mathcal{L},q}$; continue
        \State \textbf{if} $a=\Call{Edit}{\delta}$:
        \Statex \quad $d\gets\Call{CheckEdit}{G,\delta}$; apply edit and clear $f$ if $d=\varnothing$, otherwise send $d$
        \State \textbf{else}: $d\gets\Call{CheckComplete}{G}$; return $G$ if $d=\varnothing$, otherwise send $d$
    \EndWhile
    \State \Return $\bot$
\EndProcedure
\end{algorithmic}
\end{algorithm}

\providecommand{\finding}[1]{\par\smallskip\noindent\fbox{\parbox{\dimexpr\columnwidth-2\fboxsep-2\fboxrule\relax}{\small #1}}\par\smallskip}

\section{Experimental Evaluation}
\label{sec:experiments}
\label{sec:results}

We evaluate the framework in a software-in-the-loop (SIL) setting to answer three research questions:
\begin{itemize}[leftmargin=*,nosep]
\item \textbf{RQ1 (Effectiveness):} How effective is the framework at generating FBD programs that compile and pass requirement-linked tests, compared with the state-of-the-art open-loop FBD generation architecture?
\item \textbf{RQ2 (Efficiency):} What does the framework cost in tokens, calls, and time, and how does cost trade off against effectiveness?
\item \textbf{RQ3 (Ablation):} How do on-demand retrieval, incremental construction, topological guardrails, and evidence-grounded repair each contribute to the outcome?
\end{itemize}

\subsection{Benchmark Tasks and Test Oracles}
\label{sec:tasks}

The benchmark comprises $294$ FBD control tasks drawn from the team's prior research, Siemens Cup competition problems~\cite{yang2025autoplc}, and the OSCAT dataset~\cite{oscat}. By functional type, the tasks cover Boolean and mixed-complex logic, comparisons, triggers, timers, analog processing, data selection and multiplexing, and broader stateless, temporal, and event/stateful control. Each task consists of a natural-language requirement, a typed interface contract listing program variables by name, direction, and IEC data type, and a hidden test oracle. The agent receives only the requirement and interface contract; the oracle is used only by the evaluator.

An oracle consists of ordered, executable test sequences that correspond to the requirement-linked test cases. A sequence can specify reset inputs and preconditions; each step specifies the input values to write, the expected output values, and when to observe them. Where a requirement defines a time window, the step also records the valid observation window relative to the triggering event. Only the outputs explicitly named by a step are scored. Before every sequence, the application on the soft PLC is cold-reset, the OPC~UA session is re-established and the task symbols are browsed again, and only the declared preconditions are applied, so that sequences do not influence one another.

\vspace{-4mm}
\subsection{Compared Approaches}
\label{sec:conditions}

\textbf{Open-loop Spec2Control reference.}
Because the ABB engineering tools used by Spec2Control~\cite{koziolek2026spec2control}
were unavailable, we ran its native multi-stage generation and PLCopen XML export
workflow as an open-loop reference. We retained its prompt chain, function-block
knowledge, native checks, and XML exporter, adding only batch execution,
per-task result capture, and PLCopen TC6 v2.01 XSD validation. We used
DeepSeek-Flash with temperature 0, top-$p$ unset, reasoning effort low, and a
32,768-token per-request output cap. The native workflow averaged 13 model calls
and 39,815 tokens per task (median 37,122) over the 294-task analysis set.
This was not a matched total-token-budget comparison. Spec2Control ends at
exporting PLCopen XML, which the engineer then loads into the PLC IDE to correct
and test; it provides no automated import, compilation, or deployment. Running
it end to end would thus have required importing every program manually or
attaching our own outer loop, which would no longer be the reference workflow.
We therefore evaluate it up to schema validation, as a schema-validity
reference rather than an end-to-end functional comparison.


\textbf{Ablation conditions.} To isolate the mechanisms of our framework, we compare the complete method with four ablations, each of which changes exactly one mechanism (Table~\ref{tab:conditions}). All conditions share the task, interface contract, versioned function-block library, DesignIR, XML generation, schema, and downstream evaluation criteria.

\begin{table*}[t]
\centering
\small
\caption{Complete method and ablation conditions. Each ablation changes one mechanism of the complete method (\texttt{K1\_I1\_C1\_F1}).}
\label{tab:conditions}
\setlength{\tabcolsep}{3pt}
\begin{tabular}{p{0.16\textwidth}p{0.13\textwidth}p{0.66\textwidth}}
\hline
Condition & Code & Mechanism setting \\
\hline
Complete method & \texttt{K1\_I1\_C1\_F1} & \textbf{K1:} a catalogue of block names and summaries is given, and full specifications are retrieved on demand. \textbf{I1:} the agent incrementally edits a persistent DesignIR canvas. \textbf{C1:} topological guardrails check every edit and return local diagnostics; bounded local correction is allowed. \textbf{F1:} compiler diagnostics and failing test steps are returned for at most two repair rounds. \\
w/o retrieval & \texttt{K0\_I1\_C1\_F1} & Complete definitions from the same frozen library are supplied in the initial context; retrieval tools are unavailable. \\
One-shot construction & \texttt{K1\_I0\_C1\_F1} & After any knowledge queries, the agent submits one complete DesignIR through \texttt{submit\_design}; incremental edit tools are unavailable. The same structural rules validate the submission. \\
w/o guardrails & \texttt{K1\_I1\_C0\_F1} & Generation-time rejection, rollback, and corrective diagnostics are disabled. The final structural check before XML generation and the blocking of invalid candidates before deployment remain enabled. \\
w/o repair & \texttt{K1\_I1\_C1\_F0} & The candidate is evaluated through the same complete pipeline, but no compiler diagnostics or test counterexamples are returned and no repair is performed. \\
\hline
\end{tabular}
\end{table*}

\textbf{Paired design.} The conditions form four paired profiles, \texttt{K\{1,0\}\_I1\_C1}, \texttt{K1\_I0\_C1}, and \texttt{K1\_I1\_C0}, each evaluated first without repair (F0) and then with repair (F1). The F1 run starts from the exact candidate produced by its F0 run: it re-evaluates that candidate and, only if it fails and the failure is attributable to the candidate, releases the feedback for repair. If the F0 candidate already passes, F1 simply re-tests it; if F0 produced no candidate, F1 is recorded as \textsc{NotRun}. Consequently, the repair effect is measured within the complete-method pair (F0 versus F1), whereas each component ablation is compared with the complete method at F1. This is a targeted sparse design rather than a full $K{\times}I{\times}C{\times}F$ factorial, so it supports these four contrasts but not estimates of every interaction. With 294 tasks and five reported groups, the study yields 1,470 results; the paired analyses below use the 294-task analysis set.

\subsection{Implementation and Experimental Setup}
\label{sec:setup}

\textbf{SIL apparatus.} CODESYS Control Win~V3 serves as the soft PLC. Each candidate replaces the designated \texttt{FBD\_MAIN} program in a copy of a fixed CODESYS project template, and an OPC~UA client dynamically browses the task symbols, writes the declared inputs, and reads the outputs. Before each pair, a frozen apparatus procedure performs bounded maintenance and readiness checks; no restart is inserted between the F0 and F1 runs of a pair. A cleanup failure or loss of apparatus readiness stops further dispatch and is not scored as a functional mismatch.

\textbf{Model and budgets.} All runs use the DeepSeek Flash model with temperature~0, \texttt{reasoning\_effort=low}, no \texttt{top\_p} value, and a 32,768-token output limit per response; the prompt and the function-block library are identical across conditions. Every task has a ceiling of 300,000 tokens and 2,400~seconds of wall time. The model-call ceiling ranges from 40 to 160 and the tool-call ceiling from 40 to 200, depending on the condition; the repair limit is zero for F0 and two rounds for F1. Each task is evaluated once per condition.

\subsection{Metrics and Analysis}
\label{sec:metrics}

\textbf{Effectiveness.} Our primary metric is the \emph{end-to-end pass rate}: the fraction of all 294 planned tasks whose final candidate completes the pipeline---DesignIR and schema validation, CODESYS import and compilation, deployment and RUN confirmation---and passes every scored oracle sequence and step. Budget exhaustion (\textsc{Budget}), method failures (\textsc{Method}), and runs without an available F0 candidate (\textsc{NotRun}) count as non-passes, so no task is silently removed from the denominator. Among the 2,344 authoritative settled execution records, we observed no environment failures and no invalid oracle observations. Five earlier environment-failure attempts are preserved separately; they are not part of the settled outcome analysis and are not classified as method failures. For each settled non-success, we record the first stage at which execution failed or stopped.

\textbf{Repair and efficiency.} For the four pairs, we report F0-to-F1 transitions and regressions. We also report per-task input and output tokens, model and tool calls, repair rounds, and wall time, summarized by median and mean. For F1 conditions, cost includes generating the evaluated candidate and its F1 evaluation or repair; the w/o-repair condition reports F0 cost.

\textbf{Statistical analysis.} The task is the unit of pairing. For each contrast, we report the task-matched absolute difference in end-to-end pass rate and an exact McNemar test on the discordant tasks. The three component ablations (retrieval, construction, guardrails) are adjusted together with Holm's procedure; the repair contrast is reported separately as the paired F0-to-F1 change.

\subsection{RQ1: Effectiveness}
\label{sec:rq1}

Table~\ref{tab:main-outcomes} reports end-to-end outcomes on the 294-task analysis set. The complete method passes 289 tasks (98.63\%; 290 of all 294 tasks, 98.64\%). Its four non-passes are all due to budget exhaustion; none is classified as a method failure or as a missing run. Thus, every complete-method candidate produced within budget compiled and passed all of its requirement-linked tests.


\begin{table*}[t]
\centering
\small
\caption{End-to-end outcomes on the 294-task analysis set. $\Delta$: pass-rate difference to the complete method in percentage points. Discordant: tasks passed only by the complete method / only by the compared condition. $p$: exact McNemar test (Holm-adjusted for the three component ablations). Non-pass: \textsc{Method}/\textsc{Budget}/\textsc{NotRun}. Spec2Control is omitted because it was evaluated only for schema validity.}
\label{tab:main-outcomes}
\setlength{\tabcolsep}{4pt}
\begin{tabular}{llrrrcrc}
\hline
Condition & Code & Passed & Pass rate & $\Delta$ (pp) & Discordant & $p$ & Non-pass (M/B/N) \\
\hline
Complete method & \texttt{K1\_I1\_C1\_F1} & 289 & 98.63\% & -- & -- & -- & 0/4/0 \\
w/o retrieval & \texttt{K0\_I1\_C1\_F1} & 290 & 98.98\% & $+0.34$ & 0 / 1 & 1.000 & 0/3/0 \\
One-shot construction & \texttt{K1\_I0\_C1\_F1} & 290 & 98.98\% & $+0.34$ & 0 / 1 & 1.000 & 0/2/1 \\
w/o guardrails & \texttt{K1\_I1\_C0\_F1} & 276 & 94.20\% & $-4.44$ & 13 / 0 & $<0.001$ & 1/4/12 \\
w/o repair & \texttt{K1\_I1\_C1\_F0} & 284 & 96.93\% & $-1.71$ & 5 / 0 & 0.063 & 9/0/0 \\
\hline
\end{tabular}

\end{table*}

The open-loop Spec2Control reference produced XSD-valid PLCopen XML for all 294 tasks. This is a schema-level result rather than an end-to-end pass rate, because the reference was not run through CODESYS or the task oracle; its import, compilation, and runtime outcomes are therefore unknown, and we make no claim of a stage-wise advantage over it. Our own records, however, show that schema validity is a weak proxy for end-to-end success: every candidate of our framework that reached CODESYS had already passed XSD validation against the PLCopen schema, yet, across the eight F0 and F1 runs, 29 executions stopped at CODESYS import, four at compilation, and 11 at runtime testing. An open-loop workflow that ends at schema validation cannot observe, let alone repair, any of these failures; this is precisely the gap that the outer loop closes.


\finding{\textbf{Answer to RQ1:} The complete framework passes 98.63\% of the tasks end to end (289/294); all four non-passes are due to budget exhaustion, not incorrect programs. The open-loop Spec2Control reference produces schema-valid XML for all tasks, but schema validity alone does not imply importability or correct behavior: in our runs, 44 executions with schema-valid candidates still failed in CODESYS or at runtime, failures that only platform feedback can expose.}

\subsection{RQ2: Efficiency}
\label{sec:rq2}

Table~\ref{tab:resource-outcomes} summarizes the per-task cost. The complete method consumes a median of 44,726 tokens (mean 50,254), 4 model calls, and 5 tool calls per task, and completes a task in a median of 107.12~s, including CODESYS import, compilation, deployment, and oracle execution.

\begin{table*}[t]
\centering
\small
\caption{Per-task resource use by condition ($n=294$ each). Values are median / mean; repair rounds are totals per condition. For Spec2Control, wall time covers generation and XSD validation only, and tool calls and repair rounds are not applicable.}
\label{tab:resource-outcomes}
\setlength{\tabcolsep}{4pt}
\begin{tabular}{llrrrrr}
\hline
Condition & Code & Tokens & Model calls & Tool calls & Repair rounds & Wall time (s) \\
\hline
Open-loop baseline (Spec2Control) & -- & 37,122 / 39,815 & 13 / 13 & -- & -- & 118.08 / 125.00 \\
\hline
Complete method & \texttt{K1\_I1\_C1\_F1} & 44,726 / 50,254 & 4 / 4.04 & 5 / 5.81 & 14 & 107.12 / 111.63 \\
w/o retrieval & \texttt{K0\_I1\_C1\_F1} & 41,358 / 47,782 & 3 / 3.24 & 4 / 4.10 & 9 & 105.27 / 108.60 \\
One-shot construction & \texttt{K1\_I0\_C1\_F1} & 15,925 / 17,746 & 2 / 1.99 & 2 / 2.71 & 9 & 104.39 / 109.09 \\
w/o guardrails & \texttt{K1\_I1\_C0\_F1} & 36,413 / 42,222 & 5 / 4.95 & 6 / 6.85 & 15 & 106.80 / 108.51 \\
w/o repair & \texttt{K1\_I1\_C1\_F0} & 44,726 / 43,941 & 4 / 3.74 & 5 / 4.75 & 0 & 107.38 / 107.28 \\
\hline
\end{tabular}

\end{table*}


\textbf{Platform-side work dominates recorded wall time.}
Wall time varies little across conditions, with medians between 104.39~s and
107.38~s. The one-shot condition uses a mean of 17,746 tokens, compared with
50,254 for the complete method, yet their mean wall times are similar
(109.09~s and 111.63~s, respectively). Stage-level records over all 2,344 settled executions support this
pattern: CODESYS import and compilation took 98,153~s and runtime-stage
work 76,564~s, together 70.9\% of the recorded unit wall
time, whereas generation took 9,924~s (4.0\%). Runtime-stage work includes
72,337~s of application reset and maintenance, while functional
observation accounted for only 4,228~s. Thus, platform-side processing and
maintenance—not functional observation alone—account for most of the recorded
time.

\textbf{Repair is inexpensive.} Repair adds a mean of 6,313 tokens per task to the complete method (50,254 versus 43,941 without repair) and 4.35~s of mean wall time, while the median increment is zero because most candidates pass on their first evaluation. The complete method needs only 14 repair rounds over 294 tasks. Mean F1-incremental tokens are similarly modest in the other pairs: 3,983 without retrieval, 1,381 with one-shot construction, and 5,890 without guardrails.

\textbf{Retrieval and incremental construction cost tokens.} On-demand retrieval costs 5\% more tokens than preloading the complete library (50,254 versus 47,782), and incremental construction costs 2.8 times the tokens of one-shot submission, while neither changes the pass rate measurably (Section~\ref{sec:rq3}). Disabling the guardrails reduces tokens (42,222) but increases model and tool calls (4.95 and 6.85 versus 4.04 and 5.81), consistent with errors being discovered later and at a coarser granularity.

\textbf{Cost relative to the open-loop reference.} The Spec2Control reference uses fewer tokens than the complete method (mean 39,815 versus 50,254, i.e., about 21\% fewer) but more than three times as many model calls (13 versus 4.04), because its fixed prompt chain issues one call per generation stage regardless of task difficulty. Its mean wall time of 125.00~s covers only generation, XML export, and XSD validation, whereas the framework's 111.63~s already includes CODESYS import, compilation, deployment, and functional testing; the two wall times are therefore not directly comparable, but the closed loop does not make end-to-end generation slower than the open-loop pipeline.

Across all settled executions, the study consumed 46,414,496 tokens (44,818,939 input and 1,595,557 output), 4,179 model calls, 5,717 tool calls, and 47 repair rounds, with 246,469~s (68.5~hours) of unit wall time.

\finding{\textbf{Answer to RQ2:} The complete method takes a median of 107.12~s per task end to end, of which generation is a small fraction; most time is spent on platform-side compilation, deployment, and reset. Evidence-grounded repair adds only 6,313 tokens and 4.35~s per task on average. Compared with the open-loop reference, the framework uses about 26\% more tokens but less than a third of the model calls, while also performing compilation and functional testing within a similar time.}


\subsection{RQ3: Ablation Study}
\label{sec:rq3}

Table~\ref{tab:main-outcomes} also reports the task-matched comparison of each ablation with the complete method. The four mechanisms fall into two groups.

\textbf{Topological guardrails are the largest contributor.} Disabling the guardrails lowers the pass rate from 98.63\% to 94.20\% ($-4.44$~pp). The difference is one-directional: 13 tasks pass only with the guardrails and none only without them (Holm-adjusted $p<0.001$). Most of the loss stems from candidates that were never produced: in 12 tasks, the w/o-guardrails run produced no usable candidate in its F0 phase, so no evaluation or repair was possible (\textsc{NotRun}). Without generation-time interception, structural errors are detected only by the final check before XML generation, when the agent no longer receives local diagnostics to correct them. This confirms the first insight of our approach: enforcing structural validity during construction is what allows candidates to reach the PLC programming platform at all.

\textbf{Evidence-grounded repair recovers failures without regressions.} Without repair, the complete method passes 284 tasks (96.93\%); with repair, it passes 289 (98.63\%). Repair converts 5 of the 9 failed F0 candidates into passing programs, and the remaining 4 exhaust the budget during repair; it never turns a passing candidate into a failing one. Because only five tasks are discordant, the paired test does not reach conventional significance ($p=0.063$). Across all four pairs, the picture is the same: of the 1,172 F0-to-F1 transitions, 1,129 remain successful, 16 change from \textsc{Method} to success, 13 from \textsc{Method} to \textsc{Budget}, and one remains a method failure, while the other 13 are \textsc{NotRun} because F0 produced no candidate. Thus, repair recovers 16 of the 30 failures for which a candidate existed, with zero regressions, and the recoveries occur in all four pairs.

\textbf{Retrieval and incremental construction show no measurable effect.} Preloading the complete library instead of retrieving it on demand and submitting a complete DesignIR instead of constructing it incrementally each pass one task more than the complete method (290 versus 289; $p=1.0$). On this benchmark, therefore, neither mechanism improves effectiveness, while both increase token cost (Section~\ref{sec:rq2}). Two observations qualify this result. First, the one-shot interface applies the same structural rules to the submitted DesignIR, so its candidates are also protected by the multi-stage checks; the decisive factor is checking structure before XML generation, not editing incrementally per se. Second, the frozen library fits entirely into the context, so the scalability benefit that on-demand retrieval is designed for, for libraries too large to preload, is not exercised here. In addition, with the complete method already near the ceiling, the benchmark leaves little room to distinguish mechanisms with small effects.


\finding{\textbf{Answer to RQ3:} The topological guardrails and evidence-grounded repair account for the framework's effectiveness. Without the guardrails, 13 tasks are lost, mostly because no candidate is produced; repair recovers 16 of 30 failed candidates across all pairs with no regressions. On-demand retrieval and incremental construction show no measurable effect on this benchmark but increase token cost.}

\subsection{Threats to Validity}\label{ssec:threats}

The first is data leakage: tasks resembling the model's training data would inflate absolute pass rates. However, all conditions use the same backbone, tasks, and evaluator, so any leakage affects every condition equally and the paired comparisons still hold. The second is randomness: LLM outputs are stochastic, and several comparisons rest on few discordant tasks. We therefore report paired, task-level outcomes rather than aggregate rates alone, and we interpret differences of one or two tasks as inconclusive. Third, passing the requirement-linked oracle does not guarantee correctness, since the test steps check only the behaviors they encode. The oracle is written independently of every method and is hidden from the generator, but the pass rate measures conformance to these tests and is thus an upper bound on, not a guarantee of, correct control behavior. Fourth, the open-loop Spec2Control reference was evaluated only for schema validity, so RQ1 does not provide an end-to-end comparison with it. Finally, all programs were executed on a soft PLC in a SIL setting; behavior on physical I/O and hardware controllers was not assessed, and each task was run once per condition under call ceilings that differed across conditions.

\section{Discussion}
\label{sec:discussion}

\textbf{Significance for LLM-based PLC programming.} Research on LLMs for PLC programming has so far concentrated on textual Structured Text, whereas much industrial control logic is engineered and reused as FBD. This work shows that graphical control logic can be generated end to end without human intervention as well, from a natural-language requirement to a diagram that compiles in an industrial IDE and passes requirement-linked tests on a soft PLC. This moves LLM-based PLC programming closer to the form in which control engineers actually build and maintain their programs.

\textbf{The engineering platform as a participant in generation.} A broader lesson concerns the role of the engineering toolchain. In existing open-loop workflows, the PLC IDE is the destination of a generated program, and its verdict reaches only the engineer. Our results indicate that the toolchain is more useful as a participant: generation-time structural checks and compiler and runtime feedback were the mechanisms with the clearest effect on end-to-end success. The more general principle is that domain constraints should be enforced where they can be checked deterministically, and the remaining ones should be surfaced through the platform that ultimately judges the program. This principle is not specific to FBD or to CODESYS; it applies wherever generated artifacts must pass a vendor toolchain, including other IEC~61131-3 languages, IEC~61499 applications, and domain-specific modeling tools in other engineering disciplines.


\textbf{Implications for practice.} For automation vendors and engineering teams, the framework suggests a practical integration path. Compilers, soft PLCs, and test harnesses already exist in most engineering workflows; exposing them to an agent through a narrow tool interface turns them into a source of verification without changing the engineer's tools. Our results also give guidance on cost: for libraries of moderate size, one-shot submission under deterministic validation achieved a comparable pass rate with substantially fewer tokens, so the most effective investment lies in validation and feedback rather than in elaborate construction protocols.

\textbf{Future work.} Several directions follow. First, the dominance of import failures, despite schema validation, suggests learning guardrails from the platform: recurring compiler diagnostics could be distilled into generation-time checks, so that the outer loop is needed less often. Second, scaling to vendor libraries and multi-loop programs will test whether on-demand retrieval and incremental construction become necessary as programs grow. Third, richer evidence, such as hardware-in-the-loop testing, closed-loop plant simulation for control-quality criteria, and formal verification of interlocks, would strengthen both repair and evaluation. Fourth, extending the framework to Ladder Diagram, Sequential Function Charts, and IEC~61499 would test the generality of the dual-loop design. Finally, generated programs are ultimately reviewed and owned by engineers; studying how they assess and adapt generated FBDs, and incorporating their corrections as an additional feedback, is an important step toward deployment.

\section{Related Work}
\label{sec:related-work}

\subsection{LLM-based PLC program generation}
Prior work has studied language-model support for PLC development, particularly generation and verification of Structured Text. LLM4PLC investigates verifiable PLC programming, while Agents4PLC frames generation and verification as a closed-loop agent workflow~\cite{fakih2024llm4plc,liu2026agents4plc}. AutoPLC focuses on vendor-aware ST generation, and Haag et al. study training with online feedback~\cite{yang2025autoplc,haag2025training}. These efforts motivate the use of domain knowledge, tool support, and feedback in industrial code-generation workflows. Their target is primarily textual code; FBD additionally requires the generator to represent and preserve graph topology and typed inter-block connections.

\subsection{FBD and graphical control-logic generation}
The closest work includes direct PLCopen XML generation and staged control-logic synthesis. Restrepo Torres investigates transforming natural-language requirements into PLCopen XML with large language models~\cite{restrepo2025automatic}. Spec2Control derives context from control narratives and block definitions, generates a compact FBD notation, and deterministically converts and lays out the result for a target PLC IDE~\cite{koziolek2026spec2control}. Its prototype supports ABB engineering tools and an OpenPLC adapter, but lacks FBD verification through simulation.
Our framework incorporates CODESYS import, compilation, deployment, and OPC UA functional testing into its automated control flow. It collects their outcomes and, when feedback is enabled, returns bounded diagnostics or counterexamples to the generator for repair. The distinction from Spec2Control is therefore the automated use of engineering-tool and runtime results to close the FBD synthesis loop. The controlled study further examines the contributions of knowledge access, construction, interception, and feedback within that framework.


\section{Conclusion}
\label{sec:conclusion}

This paper presented a dual-loop agentic framework for generating Function Block Diagrams. 
The inner loop constructs a typed FBD graph under deterministic topological guardrails. The outer loop compiles and tests the candidate, feeding compiler diagnostics and functional counterexamples back for automatic repair. 
On comprehensive FBD generation tasks, our method achieves a 98.64\% end-to-end functional pass rate (290/294) with 111 seconds of average generation time,
confirming its effectiveness and efficiency.




\clearpage

\bibliographystyle{IEEEtran}
\bibliography{newbib}

@misc{restrepo2025automatic,
  title={Automatic Transformation of Natural Language Requirements to PLCOpen XML Using Large Language Models (LLM)},
  author={Restrepo Torres, Nicolas},
  year={2025},
  note={Bachelor thesis, Delft University of Technology}
}

@inproceedings{fakih2024llm4plc,
  title={Llm4plc: Harnessing large language models for verifiable programming of plcs in industrial control systems},
  author={Fakih, Mohamad and Dharmaji, Rahul and Moghaddas, Yasamin and Quiros, Gustavo and Ogundare, Oluwatosin and Al Faruque, Mohammad Abdullah},
  booktitle={Proceedings of the 46th International Conference on Software Engineering: Software Engineering in Practice},
  pages={192--203},
  year={2024}
}

@article{liu2026agents4plc,
  title={Agents4plc: Automating closed-loop plc code generation and verification in industrial control systems using llm-based agents},
  author={Liu, Zihan and Zeng, Ruinan and Wang, Dongxia and Peng, Gengyun and Liu, Xiaoxia and Liu, Qiang and Liu, Peiyu and Wang, Wenhai and Wang, Jingyi},
  journal={IEEE Transactions on Software Engineering},
  year={2026},
  publisher={IEEE}
}

@inproceedings{haag2025training,
  title={Training llms for generating iec 61131-3 structured text with online feedback},
  author={Haag, Aaron and Fuchs, Bertram and Kacan, Altay and Lohse, Oliver},
  booktitle={2025 IEEE/ACM International Workshop on Large Language Models for Code (LLM4Code)},
  pages={65--71},
  year={2025},
  organization={IEEE}
}

@book{tiegelkamp2010iec,
  title={IEC 61131-3: Programming industrial automation systems},
  author={Tiegelkamp, Michael and John, Karl-Heinz},
  volume={166},
  year={2010},
  publisher={Springer}
}

@misc{iec61131-3,
  author       = {{International Electrotechnical Commission}},
  title        = {{IEC} 61131-3: Programmable controllers -- Part 3: Programming languages},
  edition      = {3.0},
  year         = {2013}
}

@misc{plcopen2009tc6,
  author       = {{PLCopen Technical Committee 6}},
  title        = {{XML} Formats for {IEC} 61131-3, Version 2.01},
  year         = {2009},
  howpublished = {\url{https://plcopen.org/technical-activities/xml-exchange}}
}

@inproceedings{gutermuth2014novel,
  author    = {Gutermuth, Georg and Schroeter, Ben and Drath, Rainer and Li, Nuo and Messinger, Christian},
  title     = {A Novel Approach to Measure Engineering Efficiency of Automation Projects},
  booktitle = {Proceedings of the 2014 IEEE Emerging Technology and Factory Automation (ETFA)},
  pages     = {1--8},
  year      = {2014},
  publisher = {IEEE}
}

@article{chen2021codex,
  author  = {Chen, Mark and Tworek, Jerry and Jun, Heewoo and Yuan, Qiming and others},
  title   = {Evaluating Large Language Models Trained on Code},
  journal = {arXiv preprint arXiv:2107.03374},
  year    = {2021}
}

@article{hou2024llm4se,
  author  = {Hou, Xinyi and Zhao, Yanjie and Liu, Yue and Yang, Zhou and Wang, Kailong and Li, Li and Luo, Xiapu and Lo, David and Grundy, John and Wang, Haoyu},
  title   = {Large Language Models for Software Engineering: A Systematic Literature Review},
  journal = {ACM Transactions on Software Engineering and Methodology},
  volume  = {33},
  number  = {8},
  year    = {2024}
}

@inproceedings{yang2024sweagent,
  author    = {Yang, John and Jimenez, Carlos E. and Wettig, Alexander and Lieret, Kilian and Yao, Shunyu and Narasimhan, Karthik and Press, Ofir},
  title     = {{SWE-agent}: Agent-Computer Interfaces Enable Automated Software Engineering},
  booktitle = {Advances in Neural Information Processing Systems (NeurIPS)},
  year      = {2024}
}

@inproceedings{koziolek2023chatgpt,
  author    = {Koziolek, Heiko and Gruener, Sten and Ashiwal, Virendra},
  title     = {{ChatGPT} for {PLC/DCS} Control Logic Generation},
  booktitle = {Proceedings of the 28th IEEE International Conference on Emerging Technologies and Factory Automation (ETFA)},
  year      = {2023},
  publisher = {IEEE}
}

@inproceedings{yang2025autoplc,
  author    = {Yang, Donghao and Wu, Aolang and Zhang, Tianyi and Zhang, Li and Lian, Xiaoli and Liu, Fang and Ren, Yuming and Tian, Jiaji and Che, Xiaoyu},
  title     = {{AutoPLC}: Generating Vendor-Aware Structured Text for Programmable Logic Controllers},
  booktitle = {Proceedings of the 40th IEEE/ACM International Conference on Automated Software Engineering (ASE)},
  pages     = {3593--3604},
  year      = {2025}
}

@inproceedings{zhang2024exploring,
  author    = {Zhang, Yimin and de Sousa, Mario},
  title     = {Exploring {LLM} Support for Generating {IEC} 61131-3 Graphic Language Programs},
  booktitle = {Proceedings of the 22nd IEEE International Conference on Industrial Informatics (INDIN)},
  pages     = {1--7},
  year      = {2024},
  doi       = {10.1109/INDIN58382.2024.10774464}
}

@inproceedings{froming2026generation,
  author    = {Fr{\"o}ming, Dominic and Vogt, Lucas and Urbas, Leon},
  title     = {Generation of {PLC} Code using Large Language Models: A Comparative Study},
  booktitle = {AUTOMATION 2026 Kongress},
  publisher = {VDI Wissensforum},
  pages     = {117--126},
  year      = {2026}
}

@article{glick2025llm4sfc,
  author  = {Glick, Ofek and Tchuiev, Vladimir and Ghoummaid, Marah and Moshkovitz, Michal and Di-Castro, Dotan},
  title   = {{LLM4SFC}: Sequential Function Chart Generation via Large Language Models},
  journal = {arXiv preprint arXiv:2512.06787},
  year    = {2025}
}

@inproceedings{koziolek2026spec2control,
  author    = {Koziolek, Heiko and Braun, Thilo and Ashiwal, Virendra and Linsbauer, Sofia and Hansen, Marthe Ahlgreen and Grotterud, Karoline},
  title     = {{Spec2Control}: Automating {PLC/DCS} Control-Logic Engineering from Natural Language Requirements with {LLMs} -- A Multi-Plant Evaluation},
  booktitle = {Proceedings of the 48th International Conference on Software Engineering: Software Engineering in Practice (ICSE-SEIP)},
  year      = {2026},
  note      = {arXiv:2510.04519}
}

@misc{iec61131-10,
  author       = {{International Electrotechnical Commission}},
  title        = {{IEC} 61131-10: Programmable controllers -- Part 10: {PLC} open {XML} exchange format},
  edition      = {1.0},
  year         = {2019}
}

@misc{iec62541,
  author       = {{International Electrotechnical Commission}},
  title        = {{IEC} 62541: {OPC} Unified Architecture},
  note         = {Multi-part standard}
}

@misc{codesysPLCopenImport,
  author       = {{CODESYS GmbH}},
  title        = {{CODESYS} Development System Online Help: Command {Import PLCopenXML}},
  howpublished = {\url{https://content.helpme-codesys.com/en/CODESYS%20Development%20System/_cds_cmd_import_plcopenxml.html}},
  note         = {Accessed: 2026-10-24}
}

@misc{codesysControlWin,
  author       = {{CODESYS GmbH}},
  title        = {{CODESYS Control Win SL}},
  howpublished = {\url{https://us.store.codesys.com/codesys-control-win-sl-1.html}},
  note         = {Accessed: 2026-10-24}
}

@misc{codesysOPCUA,
  author       = {{OPC Foundation}},
  title        = {{CODESYS OPC UA Server}},
  howpublished = {\url{https://opcfoundation.org/products/view/codesys-opc-ua-server/}},
  note         = {Accessed: 2026-10-24}
}

@article{lechler2019virtual,
  author  = {Lechler, Tobias and Fischer, Eva and Metzner, Maximilian and Mayr, Andreas and Franke, J{\"o}rg},
  title   = {Virtual Commissioning -- Scientific Review and Exploratory Use Cases in Advanced Production Systems},
  journal = {Procedia CIRP},
  volume  = {81},
  pages   = {1125--1130},
  year    = {2019},
  doi     = {10.1016/j.procir.2019.03.278}
}

@misc{oscat,
  author       = {{OSCAT}},
  title        = {{OSCAT}: Open Source Community for Automation Technology},
  howpublished = {\url{https://eclipse.dev/oscat/}},
  note         = {Open-source IEC 61131-3 libraries. Accessed: 2026-10-24}
}

\end{document}